\documentclass{article}
\usepackage{spconf,amsmath,amssymb,graphicx,bm, mathtools}

\makeatletter
\renewcommand{\section}{\@startsection{section}{1}{\z@}%
  {-1.8ex \@plus -0.4ex \@minus -0.2ex}%
  {0.7ex \@plus 0.1ex}%
  {\normalfont\normalsize\bfseries}}

\renewcommand{\subsection}{\@startsection{subsection}{2}{\z@}%
  {-1.4ex \@plus -0.3ex \@minus -0.1ex}%
  {0.5ex \@plus 0.1ex}%
  {\normalfont\normalsize\bfseries}}
\makeatother

\usepackage{booktabs}
\usepackage{subcaption}
\usepackage{amsthm}

\newtheorem{theorem}{Theorem}
\usepackage{cite}
\usepackage[hidelinks]{hyperref}
\usepackage[capitalise,noabbrev]{cleveref}
\Crefformat{figure}{#2Fig.~#1#3}
\Crefformat{equation}{#2Eq.~(#1)#3}
\crefname{equation}{Eq.}{Eqs.}
\crefname{figure}{Fig.}{Figs.}

\Crefformat{subfigure}{#2Fig.~#1#3}
\crefname{subfigure}{Fig.}{Figs.}
\usepackage[
  range-phrase=--,
  per-mode=symbol-or-fraction,
  range-units=single,
  list-units=single,
  detect-all,
  list-final-separator={, and },
]{siunitx}
\newcommand{\Q}{\mathbf{Q}}
\newcommand{\R}{\mathbf{R}}
\newcommand{\I}{\mathbf{I}}
\newcommand{\bvec}{\mathbf{b}}
\newcommand{\hvec}{\mathbf{h}}
\newcommand{\T}{\top}

\title{Modal and Spectral Characterization of Temporal Memory in Microfluidic Molecular Communication Channels}
\name{%
\begin{tabular}{@{}c@{}}
Ruifeng Zheng$^{1}$, Lie-Liang Yang$^{3}$, Frank H.\,P. Fitzek$^{1,2}$, Pit Hofmann$^{1,2}$
\end{tabular}
}
\address{$^{1}$ Dresden University of Technology, Germany $^{2}$ CeTI, Germany $^{3}$ University of Southampton, UK}

\begin{document}
%
\maketitle
%

\begin{abstract}
This paper develops a modal-spectral framework connecting internal transport-reaction dynamics to temporal memory and frequency response in microfluidic molecular communication (MC) channels. Representing the transient Markov channel as a stable linear time-invariant system, we derive a pole-residue decomposition of its response. Exact tail-energy expressions and a dominant-mode approximation then show how modal decay rates and weights jointly determine finite-tolerance memory. Moments derived from the same Markov operator connect response timing and dispersion to zero-frequency group delay and log-magnitude curvature. Resolvent-based sensitivities further quantify how physical parameters shape the frequency response. Numerical results validate these analytical relationships and illustrate their physical implications.
\end{abstract}
\begin{keywords}
Molecular communication, microfluidics, channel memory, modal analysis, frequency response.
\end{keywords}
\section{Introduction}
\label{sec:intro}

Molecular communication (MC) conveys information through chemical signals and is well suited to biologically compatible micro- and nanoscale systems. Microfluidic MC is particularly attractive because controlled flow and surface-based molecular recognition enable reproducible environments for lab-on-chip platforms, biosensing interfaces, and bio-nano networks~\cite{farsad2016comprehensive,hamidovic2024microfluidic,zheng2025anis}. Its temporal response is governed by diffusion, advection, reversible ligand--receptor binding, and flow-out, producing memory that limits temporal resolution and causes inter-symbol interference~\cite{zheng2025DNA-Based,zheng2026molecular}.

System-theoretic and frequency-domain studies have established analytical foundations for bandwidth characterization and equalization in diffusion- and flow-based MC channels~\cite{bicen2013system,huang2021frequency,kitada2024analysis}. Models of bounded channels have clarified how boundary conditions shape communication bandwidth~\cite{kotsuka2022frequency}. Recent advances have extended frequency-domain processing to data-driven equalization and multiuser interference cancellation~\cite{xiang2026learning,gao2026frequency}. End-to-end models further incorporate ligand--receptor kinetics and electrical transduction~\cite{abdali2024frequency}, while receptor-noise spectra enable detection by exploiting differences in binding kinetics~\cite{civas2024frequency}. Building on these advances, a remaining challenge is to connect internal transport--reaction modes to finite-tolerance memory and observable spectral features within a unified analytical framework. In particular, the dominant decay rate alone does not determine memory at a prescribed tail-energy tolerance.

To this end, we build on our previous work~\cite{zheng2026system} to develop a modal-spectral framework. The main contributions are: (i) We distinguish finite-tolerance memory from asymptotic decay through a pole-residue representation, exact modal and Gramian tail-energy formulas, and a Perron-mode approximation. (ii) We derive response moments from the Markov operator and relate them to zero-frequency group delay and log-magnitude curvature. (iii) We derive resolvent-based physical-parameter sensitivities and show that the association rate and surface probe density are not separately identifiable from the transfer function alone. Numerical results validate these analytical relationships.

\textit{Notation:} $(\cdot)^*$ denotes complex conjugation, and $a_L\sim b_L$ means $a_L/b_L\to1$ as $L\to\infty$.

\section{Markov Channel and Spectral Representation}

\subsection{State-Space Channel Model}

We adopt the microfluidic Markov channel model in~\cite{zheng2026system}, with channel length $L_{\rm ch}$ and receiver position $x_{\rm RX}$. After excluding the absorbing flow-out state, $\bm{x}_k\in\mathbb{R}_{\geq0}^{N}$ collects the expected populations of the $N-1$ free states and the receiving state immediately after 
molecule release at time step $k$. The resulting discrete-time linear state-space model is
\begin{equation}
    \bm{x}_k=\Q\bm{x}_{k-1}+\bvec u_k,\qquad
    y_k=\hvec^{\T}\bm{x}_k,
    \label{eq:ss}
\end{equation}
where $u_k$ is the number of released molecules, $\bvec$ specifies the release state, and $\hvec$ selects the receiving state. The elementary transition probabilities are $p_{\rm diff}=D\Delta t/(\Delta x)^2$, $p_{\rm flow}=v\Delta t/\Delta x$, $p_{\rm bind}=k_{\rm on}c_p\Delta t$, and $p_{\rm unbind}=k_{\rm off}\Delta t$, where $c_p=\sigma_p/\Delta x$ is the effective volumetric probe concentration associated with surface density $\sigma_p$. The transient-state transition matrix is assembled from these probabilities according to~\cite{zheng2026system} and is parameterized as $\Q=\Q(\bm{\theta};\Delta x,\Delta t)$, where $\bm{\theta}=[D,v,k_{\rm on},k_{\rm off},\sigma_p]^{\T}$ contains the grid-independent physical parameters. Since flow-out is reachable from every transient state, $\Q$ is transient and substochastic, and hence its spectral radius satisfies $\rho(\Q)<1$.

For an initially cleared channel, $\bm{x}_0=\bvec u_0$, and applying the state recursion for $k\geq1$ gives
\begin{equation}
    y_k=\sum_{i=0}^{k}g_i u_{k-i},\qquad
    g_i=\hvec^{\T}\Q^i\bvec,
    \label{eq:convolution}
\end{equation}
where $\{g_i\}_{i\geq0}$ is the discrete-time channel impulse response (CIR).

\subsection{Frequency Response and Modal Representation}
Taking the $z$-transform of~\cref{eq:convolution} yields the channel transfer function
\begin{equation}
    G(z)=\sum_{i=0}^{\infty}g_i z^{-i}=\hvec^{\T}\left(\mathbf I-z^{-1}\Q\right)^{-1}\bvec.
    \label{eq:channel_transfer_function}
\end{equation}
Since $\rho(\Q)<1$, the series converges on the unit circle. The channel frequency response is therefore
\begin{equation}
    G(e^{j\omega})=\hvec^{\T}\left(\mathbf I-e^{-j\omega}\Q\right)^{-1}\bvec,
    \label{eq:channel_frequency_response}
\end{equation}
where $\omega=2\pi f\Delta t$. Its magnitude and phase describe the steady-state response to a sinusoidally modulated release. 
At zero frequency, the channel gain, i.e., the DC gain, is given by
\begin{equation}
    G(1)=\sum_{i=0}^{\infty}g_i=\hvec^{\T}(\mathbf I-\Q)^{-1}\bvec.
    \label{eq:dc_gain}
\end{equation}
For a constant release $u_k=\bar u$, the mean output converges to $y_{\infty}=\bar uG(1)$; hence, $G(1)$ is the steady-state bound-molecule count per molecule released in each time step.

To expose the modal structure of $G(z)$, we expand the CIR in~\cref{eq:convolution} for diagonalizable $\Q$ as
\begin{equation}
    g_i=\sum_{m=1}^{N} r_m\lambda_m^i,
    \label{eq:modalcir}
\end{equation}
where $\lambda_m$ is the $m$-th eigenvalue of $\Q$ and
$r_m=(\hvec^{\T}\bm{v}_m)(\bm{w}_m^{\T}\bvec)$ is its associated modal weight. The corresponding right and left eigenvectors satisfy $\Q\bm{v}_m=\lambda_m\bm{v}_m$ and $\bm{w}_m^{\T}\Q=\lambda_m\bm{w}_m^{\T}$, respectively, with the biorthogonal normalization $\bm{w}_m^{\T}\bm{v}_n=\delta_{mn}$. Taking the $z$-transform of~\cref{eq:modalcir} gives
\begin{equation}
    G(z)=\sum_{m=1}^{N}\frac{r_m}{1-\lambda_m z^{-1}}.
    \label{eq:poleresidue}
\end{equation}
Here, $|\lambda_m|$ governs modal decay, while $r_m$ captures transmitter excitation and receiver observation. A nonzero eigenvalue appears as a channel pole if and only if its associated modal weights have a nonzero sum.

\section{Memory-Spectrum Relations and Parameter Sensitivity}
\subsection{Tail Energy and Effective Memory}

The tail energy of the CIR from index $L$ onward is
\begin{equation}
    E_L\triangleq\sum_{i=L}^{\infty}|g_i|^2,
    \label{eq:memorydef}
\end{equation}
where $L\in\mathbb Z_{\geq0}$ and $E_0$ denotes the total CIR energy. For a prescribed tolerance $0<\epsilon<1$, the effective memory length is
$L_{\epsilon}\triangleq\min\left\{L:\frac{E_L}{E_0}\leq\epsilon\right\},$
with corresponding memory time $T_{\epsilon}=L_{\epsilon}\Delta t$.

\begin{theorem}[Exact and asymptotic memory characterization]
Under~\cref{eq:modalcir} and $\rho(\Q)<1$, the tail energy in~\cref{eq:memorydef} admits the exact modal representation
\begin{equation}
E_L=\sum_{m=1}^{N}\sum_{n=1}^{N}
\frac{r_m r_n^{*}(\lambda_m\lambda_n^{*})^L}
{1-\lambda_m\lambda_n^{*}}.
\label{eq:exactenergy}
\end{equation}
Let $\mathbf W$ be the unique positive-semidefinite solution of the discrete Lyapunov equation
$\mathbf W=\Q^{\T}\mathbf W\Q+\hvec\hvec^{\T}$.
The tail energy also admits the Gramian representation
\begin{equation}
E_L=(\Q^L\bvec)^{\T}\mathbf W(\Q^L\bvec).
\label{eq:gramianenergy}
\end{equation}
This representation avoids explicit cancellation among modal cross terms. If $\Q$ is primitive and $r_1\neq0$ for the Perron eigenvalue $\lambda_1=\rho(\Q)$, then
$\lim_{i\to\infty}g_{i+1}/g_i=\rho(\Q)$ and
\begin{equation}
\frac{E_L}{E_0}\sim C_1\rho(\Q)^{2L},
\qquad L\rightarrow\infty,
\label{eq:asymenergy}
\end{equation}
where $C_1=|r_1|^2/[(1-\rho(\Q)^2)E_0]$ is the normalized dominant-mode energy coefficient.
\end{theorem}

\begin{proof}
Substituting~\cref{eq:modalcir} into~\cref{eq:memorydef} and summing the convergent geometric series gives~\cref{eq:exactenergy}. For the Gramian representation, using $g_i=\hvec^{\T}\Q^i\bvec$ and writing $i=L+j$ gives~\cref{eq:gramianenergy}, with
$\mathbf W=\sum_{j=0}^{\infty}(\Q^j)^{\T}\hvec\hvec^{\T}\Q^j$.
Since $\rho(\Q)<1$, this series converges and satisfies the stated Lyapunov equation, whose solution is unique. If $\Q$ is primitive, the Perron--Frobenius theorem gives a simple dominant eigenvalue $\lambda_1=\rho(\Q)>0$~\cite{levin2017markov}. Hence, $r_1\neq0$ implies $g_i\sim r_1\lambda_1^i$, and the $(m,n)=(1,1)$ term in~\cref{eq:exactenergy} asymptotically dominates, yielding~\cref{eq:asymenergy}.
\end{proof}

The effective memory length can be computed exactly from~\cref{eq:gramianenergy}. When $L_{\epsilon}$ lies in the dominant-mode regime, \cref{eq:asymenergy} gives
\begin{equation}
L_\epsilon\approx
\left\lceil
\frac{\ln(\epsilon/C_1)}
{2\ln\rho(\Q)}
\right\rceil,
\qquad
\tau_1=-\frac{\Delta t}{\ln\rho(\Q)},
\label{eq:memory_times}
\end{equation}
where $\tau_1$ is the asymptotic modal decay time~\cite{prinz2011markov}. Unlike $\tau_1$, $T_\epsilon$ also depends on the modal weights, cross terms, and the prescribed tolerance $\epsilon$.

\subsection{Response Moments and Low-Frequency Spectrum}

Response moments complement the tail-energy measure by characterizing the timing and spread of the nonnegative CIR. Its unnormalized moments are defined as $S_k\triangleq\sum_{i=0}^{\infty}i^k g_i$, $k=0,1,2$, where $S_0=G(1)$ is the DC gain in~\cref{eq:dc_gain}. Since $\rho(\Q)<1$, matrix power-series identities give
\begin{equation}
S_1=\hvec^{\T}\Q(\I-\Q)^{-2}\bvec,\quad
S_2=\hvec^{\T}\Q(\I+\Q)(\I-\Q)^{-3}\bvec,
\label{eq:rawmoments}
\end{equation}
so that both moments can be evaluated directly from $\Q$ without truncating the CIR. Normalizing by $S_0$ gives
\begin{equation}
\mu=\frac{S_1}{S_0},\quad
m_2=\frac{S_2}{S_0},\quad
\sigma^2=m_2-\mu^2,
\label{eq:normalizedmoments}
\end{equation}
where $\mu$, $m_2$, and $\sigma^2$ denote the mean delay, second raw moment, and delay variance in samples, respectively. In physical time, the response centroid and temporal spread are $\bar{\tau}=\mu\Delta t$ and $\sigma_\tau=\sigma\Delta t$, respectively.

These moments govern the low-frequency behavior of the DC-normalized response
\begin{equation}
\Phi(\omega)=\frac{G(e^{j\omega})}{S_0}
=\sum_{i=0}^{\infty}p_i e^{-j\omega i},
\label{eq:phi}
\end{equation}
where $p_i=g_i/S_0$ are nonnegative normalized response weights satisfying $\sum_{i=0}^{\infty}p_i=1$.

\begin{theorem}[Response moments from the low-frequency spectrum]
As $\omega\rightarrow0$, the normalized response satisfies
\begin{equation}
\log\Phi(\omega)
=-j\mu\omega-\frac{1}{2}\sigma^2\omega^2
+\mathcal{O}(\omega^3).
\label{eq:cumulant}
\end{equation}
Consequently,
\begin{equation}
-\left.\frac{d\arg\Phi}{d\omega}\right|_{\omega=0}=\mu,\quad
-\left.\frac{d^2\log|\Phi|}{d\omega^2}\right|_{\omega=0}=\sigma^2.
\label{eq:momentfreq}
\end{equation}
\end{theorem}

\begin{proof}
Since $\rho(\Q)<1$, the CIR decays exponentially and its temporal moments are finite. Expanding~\cref{eq:phi} about $\omega=0$ gives $\Phi(\omega)=1-j\mu\omega-\tfrac{1}{2}m_2\omega^2+\mathcal{O}(\omega^3)$. Expanding the logarithm about $\Phi(0)=1$ and using $\sigma^2=m_2-\mu^2$ yields~\cref{eq:cumulant}; taking its imaginary and real parts gives~\cref{eq:momentfreq}.
\end{proof}

Since $S_0>0$, DC normalization does not alter the phase. When derivatives are taken with respect to physical angular frequency $\Omega=\omega/\Delta t=2\pi f$, the group delay and negative log-magnitude curvature at $\Omega=0$ equal the response centroid $\bar{\tau}=\mu\Delta t$ and temporal variance $\sigma_\tau^2=\sigma^2(\Delta t)^2$, respectively.

\subsection{Physical Parameter Sensitivity}

Physical parameters affect the channel spectrum through $\Q(\bm{\theta};\Delta x,\Delta t)$. The transfer function \cref{eq:channel_transfer_function} can be expressed as $G(z)=z\hvec^{\T}\R(z)\bvec$, where $\R(z)\triangleq(z\I-\Q)^{-1}$ is the resolvent of $\Q$. For fixed $z$, $\bvec$, $\hvec$, $\Delta x$, and $\Delta t$, the inverse-matrix differentiation identity~\cite[Sec.~2.2]{petersen2008matrix} yields
\begin{equation}
\frac{\partial G(z)}{\partial\theta}
=z\hvec^{\T}\R(z)
\frac{\partial\Q}{\partial\theta}
\R(z)\bvec,
\label{eq:sensitivity}
\end{equation}
where $\theta\in\{D,v,k_{\rm on},k_{\rm off},\sigma_p\}$. For $\theta\neq0$ and $G(e^{j\omega})\neq0$, the dimensionless relative sensitivity is defined as
\begin{equation}
\mathcal{R}_{\theta}(\omega)
=\left|
\frac{\theta}{G(e^{j\omega})}
\frac{\partial G(e^{j\omega})}{\partial\theta}
\right|,
\label{eq:relsensitivity}
\end{equation}
which quantifies the magnitude of the local relative change in the frequency response induced by a relative change in $\theta$. For fixed discretization, $k_{\rm on}$ and $\sigma_p$ enter $\Q$ only through $p_{\rm bind}=k_{\rm on}\sigma_p\Delta t/\Delta x$. Their relative sensitivities therefore coincide, implying that $k_{\rm on}$ and $\sigma_p$ are not separately identifiable from $G(z)$ without additional information.

\begin{table}[ht]
    \centering
    \caption{Simulation parameters.}
    \label{tab:simulation_parameters}
    \footnotesize
    \setlength{\tabcolsep}{3pt}
    \renewcommand{\arraystretch}{0.95}
    \vspace{-0.1cm}
    \begin{tabular}{@{}lcc@{}}
        \toprule
        \textbf{Parameter} & \textbf{Symbol} & \textbf{Value} \\
        \midrule
        Channel length
        & $L_{\rm ch}$ & $300~\si{\micro\meter}$ \\
        Receiver position
        & $x_{\rm RX}$ & $150~\si{\micro\meter}$ \\
        Diffusion coefficient
        & $D$ & $50~\si{\micro\meter\squared\per\second}$ \\
        Flow velocity
        & $v$ & $10~\si{\micro\meter\per\second}$ \\
        Association rate
        & $k_{\rm on}$ & $6\times10^{5}~\mathrm{m^3\,mol^{-1}\,s^{-1}}$ \\
        Dissociation rate
        & $k_{\rm off}$ & $3~\si{\second^{-1}}$ \\
        Surface probe density
        & $\sigma_p$ & $10^{-11}~\mathrm{mol\,m^{-2}}$ \\
        Spatial step
        & $\Delta x$ & $1~\si{\micro\meter}$ \\
        Time step
        & $\Delta t$ & $8\times10^{-4}~\si{\second}$ \\
        Memory tolerance
        & $\epsilon$ & $10^{-3}$ \\
        \bottomrule
    \end{tabular}
    \vspace{-0.3cm}
\end{table}

\section{Numerical Results}
\label{sec:numerical_results}
The numerical evaluations are implemented in Python, with the nominal parameters in~\cref{tab:simulation_parameters} used unless otherwise stated. 

\subsection{Spectral Validation}

\begin{figure}[t]
\centering
\begin{subfigure}{0.49\linewidth}
\centering
\includegraphics[width=\linewidth]{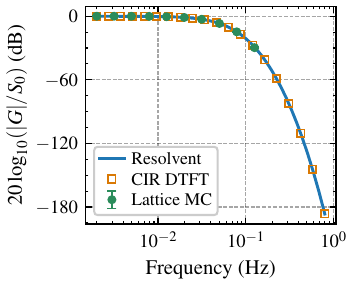}
\caption{Magnitude}
\label{fig:spectral_validation_magnitude}
\end{subfigure}
\hfill
\begin{subfigure}{0.49\linewidth}
\centering
\includegraphics[width=\linewidth]{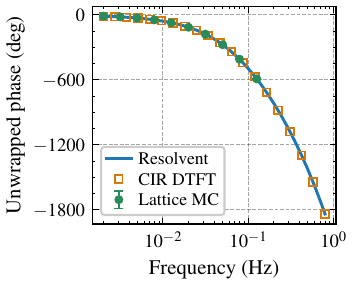}
\caption{Phase}
\label{fig:spectral_validation_phase}
\end{subfigure}
\caption{Frequency-response validation: (a) DC-normalized magnitude and (b) unwrapped phase. Lattice-particle points include approximate pointwise $95\%$ confidence intervals.}
\label{fig:spectral_validation}
\vspace{-0.5cm}
\end{figure}

\Cref{fig:spectral_validation} compares the resolvent-based frequency response with the 
discrete-time Fourier transform (DTFT) of a long CIR and lattice-particle Monte Carlo estimates. The deterministic responses are indistinguishable at the plotted scale, with $\max_f|G_{\rm DTFT}(f)-G_{\rm res}(f)|/S_0=9.6\times10^{-11}$.
\Cref{fig:spectral_validation_magnitude} shows the DC-normalized magnitude $20\log_{10}|\Phi(\omega)|$ from~\cref{eq:phi}, which exhibits a low-pass characteristic. \Cref{fig:spectral_validation_phase} shows the unwrapped phase of $G(e^{j\omega})$ in~\cref{eq:channel_frequency_response}, expressed in degrees. At DC,~\cref{eq:momentfreq} relates the log-magnitude curvature to the response variance and identifies the physical group delay with the response centroid $\bar{\tau}=\mu\Delta t$.
The Monte Carlo estimates agree with the deterministic responses at statistically resolved frequencies. Since the particles follow the transition probabilities underlying $\Q$, this comparison verifies consistency between the stochastic implementation and the analytical Markov-channel response.

\subsection{Modal Memory and Parameter Dependence}

\begin{figure}[t]
\centering
\begin{subfigure}{0.49\linewidth}
\centering
\includegraphics[width=\linewidth]{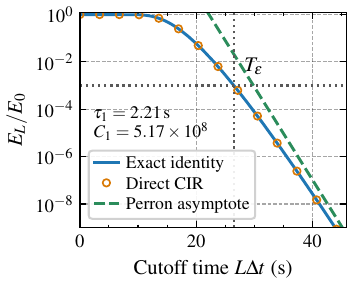}
\caption{Tail energy}
\label{fig:modal_memory_tail_energy}
\end{subfigure}
\hfill
\begin{subfigure}{0.49\linewidth}
\centering
\includegraphics[width=\linewidth]{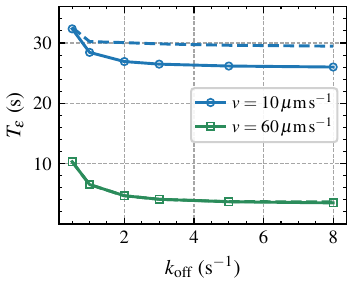}
\caption{Dissociation sweep}
\label{fig:modal_memory_dissociation_sweep}
\end{subfigure}
\caption{Effective memory: (a) Exact CIR/Gramian tail energies and the Perron asymptote; (b) exact cutoffs (solid with markers) and Perron estimates (dashed) for two flow velocities. Here, $\epsilon=10^{-3}$.}
\label{fig:modal_memory}
\vspace{-0.6cm}
\end{figure}

\Cref{fig:modal_memory_tail_energy} compares the Gramian evaluation in~\cref{eq:gramianenergy}, direct CIR summation, and the Perron asymptote. The two exact evaluations coincide at the plotted scale. At the nominal setting, $T_\epsilon\approx26.5\,\mathrm{s}$, whereas~\cref{eq:memory_times} predicts $29.9\,\mathrm{s}$ with $\tau_1\approx2.21\,\mathrm{s}$. The resulting cutoff therefore occurs before the Perron-dominated regime, showing that the slowest decay time alone does not determine finite-tolerance memory.
\Cref{fig:modal_memory_dissociation_sweep} shows that increasing $k_{\rm off}$ shortens the bound-state residence time and thereby reduces $T_\epsilon$. Faster flow further accelerates molecular clearance: at $k_{\rm off}=3\,\mathrm{s}^{-1}$, increasing $v$ from $10$ to $60\,\mu\mathrm{m}/\mathrm{s}$ reduces $T_\epsilon$ from $26.5$ to $4.1\,\mathrm{s}$. The Perron estimate becomes more accurate at the higher flow velocity, whereas the larger low-flow mismatch indicates stronger contributions from non-dominant observable modes.

\subsection{Response Moments and Physical Sensitivity}

\begin{figure}[t]
\centering
\begin{subfigure}{0.49\linewidth}
\centering
\includegraphics[width=\linewidth]{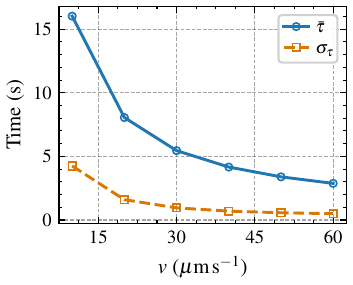}
\caption{Flow-velocity sweep}
\label{fig:moments_sensitivity_velocity}
\end{subfigure}
\hfill
\begin{subfigure}{0.49\linewidth}
\centering
\includegraphics[width=\linewidth]{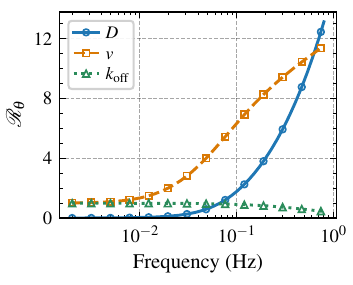}
\caption{Relative sensitivity}
\label{fig:moments_sensitivity_relative}
\end{subfigure}
\caption{Response moments and physical sensitivity: (a) Operator moments (lines) and low-frequency spectral estimates (markers) versus flow velocity; (b) analytical sensitivities (lines) and centered finite differences (markers) versus frequency.}
\label{fig:moments_sensitivity}
\vspace{-0.5cm}
\end{figure}

\Cref{fig:moments_sensitivity_velocity} shows agreement between the operator-based moments from~\cref{eq:rawmoments,eq:normalizedmoments} and the low-frequency spectral estimates from~\cref{eq:momentfreq} throughout the velocity sweep. Increasing $v$ from $10$ to $60\,\mu\mathrm{m}/\mathrm{s}$ reduces $\bar{\tau}$ from $16.03$ to $2.88\,\mathrm{s}$ and $\sigma_\tau$ from $4.25$ to $0.50\,\mathrm{s}$. Faster flow therefore produces an earlier and narrower response, corresponding to a smaller DC group delay and a flatter normalized magnitude response near DC.
\Cref{fig:moments_sensitivity_relative} reveals the frequency-dependent influence of physical parameters, with the analytical sensitivities from~\cref{eq:sensitivity,eq:relsensitivity} closely matching centered finite differences. Near DC, $\mathcal{R}_D$ is small, whereas $\mathcal{R}_v$ and $\mathcal{R}_{k_{\rm off}}$ are close to $1$, indicating stronger relative sensitivity to flow and dissociation than to diffusion. At higher frequencies, $\mathcal{R}_D$ and $\mathcal{R}_v$ increase while $\mathcal{R}_{k_{\rm off}}$ decreases. These trends indicate that the relative influence of transport parameters becomes stronger than that of dissociation at higher frequencies.

\subsection{Grid-Refinement Study}
The nominal grid is refined according to $\Delta x\mapsto\Delta x/q$ and $\Delta t\mapsto\Delta t/q^2$, with $q\in\{1,2,4\}$, while the geometry and physical parameters are held fixed. Since $c_p=\sigma_p/\Delta x$, keeping $\sigma_p$ fixed requires $c_p\mapsto qc_p$. At common physical frequencies, the normalized responses are compared using
\[
\Phi_{\Delta x}(f)=
\frac{G_{\Delta x}(e^{j2\pi f\Delta t})}{G_{\Delta x}(1)},
\qquad
e_\Phi=
\frac{\|\boldsymbol{\Phi}_{\Delta x}-\boldsymbol{\Phi}_{\rm ref}\|_2}
{\|\boldsymbol{\Phi}_{\rm ref}\|_2},
\]
where the vectors contain samples at the common frequencies and the finest grid serves as the reference. Refining $\Delta x$ from $1$ to $0.5\,\mu\mathrm{m}$ reduces $e_\Phi$ from $1.53\%$ to $0.521\%$, while $\bar{\tau}$ remains unchanged at the reported precision. Relative to the finest grid, the coarsest-grid deviations in $T_\epsilon$, $\sigma_\tau$, and $\tau_1$ are $1.5\%$, $3.6\%$, and $6.8\%$, respectively. The reported channel metrics therefore show convergence under grid refinement, although $\tau_1$ retains a more noticeable grid dependence. The reference-grid value $e_\Phi=0$ is definitional and does not imply zero continuum error.

\begin{table}[ht]
\centering
\caption{Grid-refinement results for $\epsilon=10^{-3}$.}
\label{tab:grid_convergence}
\footnotesize
\setlength{\tabcolsep}{3pt}
\begin{tabular}{@{}rrrrrr@{}}
\toprule
$\Delta x$ ($\mu$m) & $\tau_1$ (s) & $T_\epsilon$ (s) &
$\bar{\tau}$ (s) & $\sigma_\tau$ (s) & $e_\Phi$ (\%) \\
\midrule
1.00 & 2.214 & 26.50 & 16.03 & 4.250 & 1.53 \\
0.50 & 2.120 & 26.24 & 16.03 & 4.153 & 0.521 \\
0.25 & 2.073 & 26.11 & 16.03 & 4.104 & 0 \\
\bottomrule
\end{tabular}
\vspace{-0.5cm}
\end{table}

\section{Conclusion}
This paper develops a modal and spectral framework connecting the internal Markov dynamics of a microfluidic MC channel to its temporal memory and frequency response. Exact modal and Gramian tail-energy characterizations distinguish finite-tolerance memory from asymptotic Perron decay. Operator-derived moments relate the response centroid and spread to low-frequency group delay and log-magnitude curvature. Resolvent-based sensitivities further quantify how physical parameters shape the spectrum and show that $k_{\rm on}$ and $\sigma_p$ are not separately identifiable from the transfer function alone. Numerical results validate these analytical relationships. The resulting descriptors provide a basis for comparing channel configurations in terms of memory, delay, and temporal dispersion.

\vfill\pagebreak
\section{Acknowledgments}
This work was supported by the German Research Foundation (DFG) as part of Germany's Excellence Strategy -- EXC 2050/2 -- Cluster of Excellence ``Centre for Tactile Internet with Human-in-the-Loop'' (CeTI) of TUD Dresden University of Technology under project ID 390696704, and by the German Federal Ministry of Research, Technology and Space of Germany (BMFTR) as part of the research program Communication Systems ``Souverän. Digital. Vernetzt.''. Joint project 6G-life, project id number 16KIS2413K, the program “Verbundprojekt: Disruptive Kommunikationsparadigmen für technologische Souveränität, Resilienz und Shared Prosperity - Translation in Industrie und Aufbau innovativer Technologiedemonstratoren - CommUnity,” project id number 16KISS012K, and the project ``Internet of Bio-Nano-Things'' (IoBNT) with project id number 16KIS1994.


\bibliographystyle{IEEEbib}
\bibliography{refs}
\end{document}